\RequirePackage{fix-cm}
\documentclass[aps,pra,reprint,superscriptaddress,floatfix,longbibliography]{revtex4-2}
\usepackage[T1]{fontenc}
\usepackage{amsmath,amssymb,graphicx}
\usepackage{mathptmx}
\usepackage[colorlinks=true,linkcolor=blue,citecolor=blue,urlcolor=blue]{hyperref}
\newcommand{\Tr}{\operatorname{Tr}}
\hypersetup{pdftitle={Exponential Pontus-Mpemba acceleration from spin-selective Anderson localization},pdfauthor={Yefeng Song, Junxiao Chen, Xiangyu Yang, Mingdi Xu, Xiang-Ping Jiang, and Lei Pan}}
\newcommand{\vac}{\mathrm{vac}}
\newcommand{\dd}{\mathrm d}
\newcommand{\pp}{\mathrm p}
\begin{document}

\title{Exponential Pontus--Mpemba acceleration from spin-selective Anderson localization}
\author{Yefeng Song}
\affiliation{School of Physics, Nankai University, Tianjin 300071, China}
\author{Junxiao Chen}
\affiliation{School of Physics, Nankai University, Tianjin 300071, China}
\author{Xiangyu Yang}
\affiliation{School of Physics, Nankai University, Tianjin 300071, China}
\author{Mingdi Xu}
\affiliation{School of Physics, Nankai University, Tianjin 300071, China}
\author{Xiang-Ping Jiang}
\email{2015iopjxp@gmail.com}
\affiliation{School of Physics, Hangzhou Normal University, Hangzhou, Zhejiang 311121, China}
\author{Lei Pan}
\email{panlei@nankai.edu.cn}
\affiliation{School of Physics, Nankai University, Tianjin 300071, China}
\date{December 22, 2026}

\begin{abstract}
In a free-fermion chain with particle loss at one end, Anderson localization can make the relaxation time grow exponentially with chain length $L$. We show that localization also enables exponential Pontus--Mpemba acceleration. A global spin drive leaves the vacuum probability unchanged when both spin states experience identical disorder. Spin-selective disorder localizes one component and leaves the other mobile. We prepare fully polarized clouds, favoring the mobile spin. Two global sweeps separated by a hold let the initially localized clouds escape first while temporarily trapping the majority. The driven ensemble falls behind a copy relaxing directly from the same state and overtakes it after the second sweep. At fixed density we derive the limiting trace distances to the vacuum and prove that they cross once after release. For each fixed disorder strength $W>0$ and a range of fixed tolerances, almost every disorder sequence exhibits the effect for all sufficiently large $L$. The first post-release crossing time and total controlled time scale as $L^3$, and the speedup grows as $\exp[2\gamma_{\max}L+o(L)]$, set by the shortest localization length $1/\gamma_{\max}$. When the localized weight resides on the last site and equals the tolerance, the direct time grows as $L^4$ and probes the minimum Lyapunov exponent $\gamma_{\min}$.
\end{abstract}
\maketitle

\section{Introduction}
In a lattice coupled to a reservoir at one end, a single localized particle can outlive an entire cloud of mobile particles. The rate at which a particle escapes depends on the weight of its orbital at the lossy site. In a clean one-dimensional chain of length $L$, even the slowest extended orbitals have lifetimes of order $L^3$~\cite{Znid2015,Yamanaka2023}. Disorder changes this scale through Anderson localization~\cite{Anderson1958,HSS2012,Klopp2016}. An orbital centered a distance $x$ from the reservoir has a typical boundary amplitude of order $e^{-x/\xi}$, where $\xi$ is its localization length. Near the far end of the chain, the lifetime can therefore grow exponentially with $L$~\cite{Zhou2022Gap}. If a global field can exchange the populations of localized and extended orbitals, the particles with the longest lifetimes can be the first to escape.

In the Mpemba effect, a state initially farther from equilibrium overtakes one that starts closer~\cite{ME,ME_classical1,LuRaz2017,Klich2019}. Examples range from cooling and heating~\cite{ME_classical9,ME_classical5,Inverse_ME3} to phase transformations~\cite{ME_classical3,ME_classical8,ME_classical6,ME_classical7,ME_classical4} and quantum relaxation~\cite{QME1,QME101,Shapira2024,Joshi2024,Zhang2025,QME_Exp4,OpenQME13}. In open quantum systems such a reversal can arise when the more distant state has less weight in the slowest decay modes~\cite{R1,R2,Carollo2021,caldas2025exponentially}. Global rotations~\cite{Kochsiek2022}, state preparation~\cite{Moroder2024,Moroder2025}, temporary resetting~\cite{QME30,solanki2025}, and engineered dissipation~\cite{Teza2023,Peng2024,liu2025general} redistribute the weight among decay modes. The Pontus--Mpemba effect (PME) compares two paths from the same initial state~\cite{NavaEgger2025}. One copy reaches the target sooner by passing through an intermediate state, even counting the time spent preparing it. Proposed routes exploit dissipative phase transitions~\cite{NavaDPT2025}, imaginary-time evolution~\cite{QME105,Yu2026}, and the Liouvillian skin effect~\cite{LonghiPME2026}. The duration of each stage determines the net gain~\cite{Peluso2026}.

Localization has been linked to anomalous relaxation in disordered~\cite{QME5,LonghiGriffiths2026}, tilted~\cite{QME_501}, and quasiperiodic lattices~\cite{Dong2025,Xu2025,Zhou2026}. In our earlier study of dephasing chains~\cite{SongPME2026}, a mosaic potential enabled an auxiliary thermal bath to accelerate relaxation from selected clean-chain eigenstates. The same protocol accelerated relaxation from site-localized states in both clean and quasiperiodic chains. The role of disorder changes when particles can leave only at one end of the chain and the field acts globally on spin. A spin rotation can then affect the escape probability only if it changes the subsequent motion of the particles. When the loss rates of the two spins are equal and their local energy splitting is uniform, a global spin drive leaves the probability of an empty chain unchanged. The symmetry holds for arbitrary disorder common to both spins. A spatially varying spin splitting is therefore necessary for a PME under global spin control in this setting.

\begin{figure*}[t]
\includegraphics[width=.975\textwidth]{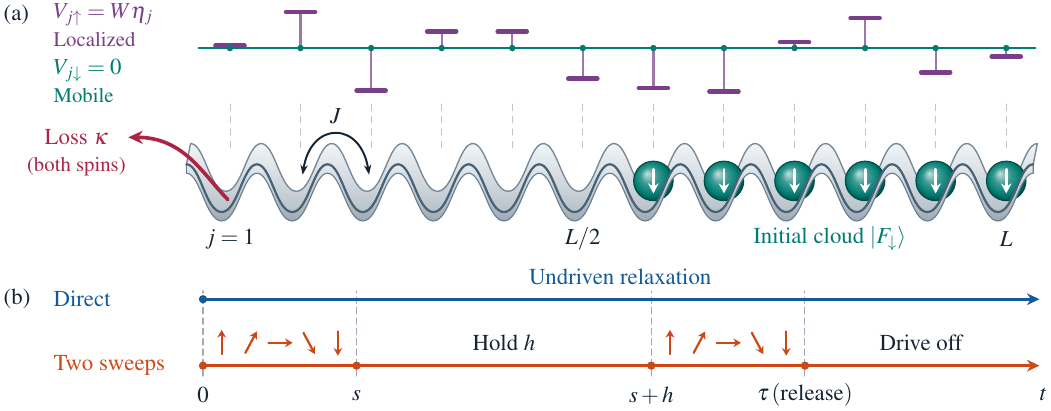}
\caption{Spin-selective disorder and boundary loss. (a) Only spin up feels the random potential. Both spins hop with amplitude $J$ and escape at site 1 at rate $\kappa$. The right half starts with one fermion per site, all down with probability $1-p$ (shown) or all up with probability $p$. (b) Hopping, disorder, and loss remain on along both paths. Orange arrows trace the global field from $+z$ through $+x$ to $-z$ in each sweep. The drive is off during the hold and after release at $\tau=2s+h$. Times are schematic.}
\label{fig:setup}
\end{figure*}

\begin{figure*}[t]
\includegraphics[width=.975\textwidth]{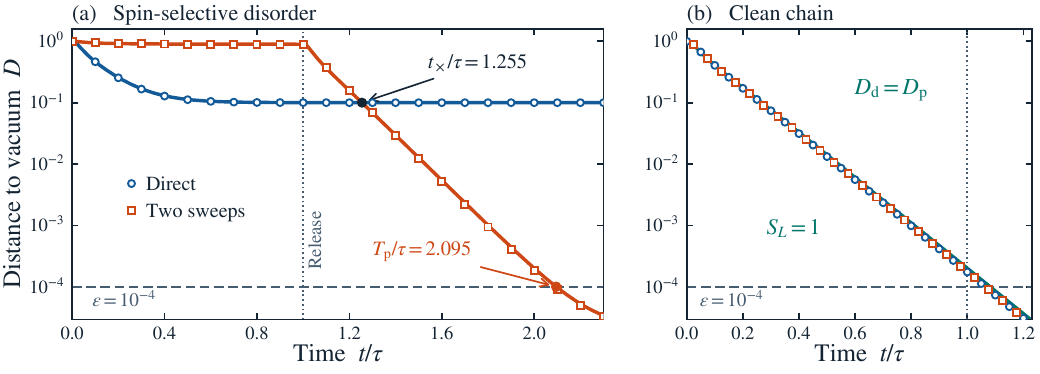}
\caption{Relaxation from the same polarized ensemble along the direct and controlled paths of Fig.~\ref{fig:setup}(b). Open symbols show $L=32$ and solid lines give the thermodynamic limits. The vertical dotted line marks release at $\tau$, and the horizontal dashed line marks $\epsilon=10^{-4}$. Both panels use $p=0.1$, $\kappa=1$, $R=9$, and the timing in Eq.~\eqref{eq:clock}. (a) With spin-selective disorder ($W=4$), the controlled distance at release is about nine times the direct distance in the limit. The curves cross at $t_\times/\tau\simeq1.255$. By $T_{\pp}/\tau\simeq2.095$ the controlled distance has reached $\epsilon$ while the direct distance remains close to $0.1$. (b) In the clean chain the two paths coincide. Symbols alternate for visibility.}
\label{fig:curves}
\end{figure*}

We introduce a random potential for spin up and leave spin down mobile [Fig.~\ref{fig:setup}(a)]. In each run the right half of the chain is filled with a fully polarized cloud, with the mobile polarization more probable. Two global spin sweeps exchange the populations for a holding time set by the clean band [Fig.~\ref{fig:setup}(b)]. The initially localized clouds can empty during the hold, while the initially mobile majority is trapped. At release the driven ensemble is farther from the vacuum, yet most of its surviving particles are now mobile. On the direct path the survivors are predominantly localized far from the loss. We calculate both trace distances to the vacuum for a common initial density matrix and a fixed disorder realization. Their limiting curves cross once after release (Fig.~\ref{fig:curves}). At fixed density the clean band edges set the $L^3$ scale of the crossing and the total controlled time. For each fixed disorder strength $W>0$, the direct time grows exponentially with $L$. A single occupied orbital with exponentially small boundary weight can keep the cloud above the prescribed distance, so the shortest localization length $1/\gamma_{\max}$ sets the almost-sure growth rate $2\gamma_{\max}$ of the gain. If only the end spin has a localized component, the plateau in the direct distance equals its weight. When that weight matches the tolerance, the direct time grows as $L^4$ and probes the longest localization length. In both preparations the fraction of runs with at least one remaining particle gives the trace distance to the vacuum.

\section{Spin-selective disorder and boundary loss}
Consider an open chain of even length $L$ with two spin states and nearest-neighbor hopping $J$. In units $\hbar=J=1$ the noninteracting target Hamiltonian is
\begin{align}
 \hat H_0={}&-\sum_{j=1}^{L-1}\sum_\sigma
 (c^\dagger_{j+1,\sigma}c_{j,\sigma}+\mathrm{H.c.})\nonumber\\
 &+\sum_{j,\sigma}V_{j\sigma} n_{j\sigma},\qquad
 V_{j,\uparrow/\downarrow}=w_j\pm v_j .
 \label{eq:lattice}
\end{align}
Particles leave from site 1 through two jump operators $\sqrt{\kappa}\,c_{1\sigma}$ of equal rate. With a spatially uniform spin drive $\hat H_{\rm s}(t)$, the Hamiltonian is $\hat H(t)=\hat H_0+\hat H_{\rm s}(t)$ and the master equation is~\cite{GKS1976,Lindblad1976,Breuer2002}
\begin{align}
 \dot\rho={}&-i[\hat H(t),\rho]\nonumber\\
 &+\kappa\sum_\sigma (c_{1\sigma}\rho c^\dagger_{1\sigma}
 -\tfrac12\{n_{1\sigma},\rho\}).
\end{align}
The vacuum is the unique stationary state of the finite target system. A one-particle mode of zero decay must vanish at the lossy end. The hopping equation then forces its amplitude to vanish at each successive site. All one-particle modes thus decay, and the mean particle number tends to zero.

The observable used to follow relaxation determines which slow modes are visible~\cite{QME20,QME26,das2025}. For example, entanglement asymmetry resolves the restoration of symmetry in spin chains and field theories~\cite{QME2,QME3,QME4,QME_Exp3,QME41,QME10} and in discrete many-body dynamics~\cite{QME8,QME9,QME901,QME902,QME903,QME904}. We follow the escape of the last particle. For an input of fixed particle number, the density matrix remains block diagonal in number, so the trace distance from the vacuum equals the probability that the chain is still occupied,
\begin{equation}
 D(t)=\tfrac12\|\rho(t)-|\vac\rangle\langle\vac|\|_1
 =1-\Pr\nolimits_t(\vac).
\end{equation}
The vacuum is invariant under spin rotations. For $v_j=v$ a single time-dependent rotation removes both the uniform splitting and the global spin drive, leaving a spin-independent spatial Hamiltonian. The rotation mixes the two jump operators while preserving their summed dissipator. The controlled and direct distances therefore obey $D_{\pp}(t)=D_{\dd}(t)$ at every $L$ and $t$ for any common potential $w_j$. A spatially varying splitting is thus necessary for a PME in this protocol. The identity extends to number-conserving interactions with spin-rotation symmetry. The relaxation laws below apply to free fermions.

\subsection{Initial state and control sequence}\label{sec:protocol}
One-dimensional lattices offer several routes to localization, including random site energies~\cite{Anderson1958}, quasiperiodic modulation in mosaic lattices and chains with power-law hopping~\cite{Mosaic1,LongRange1}, and a uniform force~\cite{Wannier1960,Wilkinson1996}. In tilted lattices the force sets the energy mismatch between neighboring sites~\cite{Scherg2021Tilt,Kohlert2023RF}. We use spin-selective disorder~\cite{Skolimowski2015,Lecoutre2022} to create, in the same lattice, a band of Anderson-localized orbitals and a band of extended orbitals. Specifically, we take
\begin{equation}
 V_{j\uparrow}=W\eta_j,\quad V_{j\downarrow}=0,\qquad
 \eta_j\overset{\rm iid}{\sim}\mathcal U[-1,1].
 \label{eq:disorder}
\end{equation}
Thus $w_j=v_j=W\eta_j/2$ on both paths, with the same realization of the disorder. The initial cloud contains $N=L/2$ fermions, one at each site of the far half $F=\{L/2+1,\ldots,L\}$. The total particle density per lattice site is $N/L=1/2$. Writing $|F_\sigma\rangle=\prod_{j\in F}c^\dagger_{j\sigma}|\vac\rangle$ in a fixed site order, we prepare the classical mixture
\begin{align}
 \rho_0={}&(1-p)|F_\downarrow\rangle\langle F_\downarrow|
             +p|F_\uparrow\rangle\langle F_\uparrow| .\label{eq:mix}
\end{align}
Each run prepares the entire cloud in the disordered band with probability $p$ or in the mobile band with probability $1-p$. We keep $p$ fixed as $L$ grows. The coherent superposition $|\Phi_p\rangle=\sqrt{1-p}\,|F_\downarrow\rangle+e^{i\varphi}\sqrt p\,|F_\uparrow\rangle$ has the same thermodynamic limits. Its interference contribution to $D(t)$ vanishes on the direct path and is bounded in magnitude by $2\sqrt{p(1-p)}\,2^{-N}$ for any drive and time (Appendix~\ref{app:exchange}).

On the controlled path in Fig.~\ref{fig:setup}(b), a global spin sweep is followed by a hold of duration $h$ under $\hat H_0$ and an identical second sweep. At local time $s u$ within either sweep, $0\le u\le1$, the added one-body Hamiltonian at every site is
\begin{align}
 H_{\rm s}(u)&=R[\cos\theta(u)\,\sigma_z+\sin\theta(u)\,\sigma_x],\nonumber\\
 \theta(u)&=\pi u^2(3-2u),\qquad R>2+W+\kappa/2 .
 \label{eq:drive}
\end{align}
Hopping, disorder, and loss remain on. Write $M=L+1$, $a=\kappa/2$, with $0<a<1$, and choose
\begin{align}
 \lambda&=\frac{4\pi^2 a}{1+a^2},\quad u_0=\frac{\ln 5000}{\lambda},\nonumber\\
 s&=2\sqrt L,\quad h=u_0 M^3,\quad \tau=h+2s.
 \label{eq:clock}
\end{align}
The field in Eq.~\eqref{eq:drive} separates the two spectral clusters throughout each sweep. The amplitude to retain the initial spin is $O(s^{-2})$ uniformly in the disorder (Appendix~\ref{app:exchange}). The slowest clean mode loses probability at rate $\lambda/M^3$ to leading order, so the same hold applies to every realization. We choose $h$ so that the clean chain is still just above the tolerance at release. In the driven disordered chain the initially up clouds have had the same opportunity to empty, but they contribute to the ensemble distance with weight $p$.

\subsection{Distance ordering and total time}
Both the reservoir~\cite{OpenQME4,OpenQME6,OpenQME8} and the system Hamiltonian~\cite{OpenQME10,wei2025quantum,QME12} influence which modes govern the approach to stationarity. Loss acts continuously on both paths, and both clocks start at preparation ($t=0$). The direct relaxation time is the first time $T_{\dd}$ at which $D_{\dd}\le\epsilon$. The controlled time $T_{\pp}$ is the first $t\ge\tau$ at which $D_{\pp}\le\epsilon$, including both sweeps and the hold~\cite{Peluso2026}. We measure the gain by $S_L=T_{\dd}/T_{\pp}$ and the lag at release by $\Delta_\tau=D_{\pp}(\tau)-D_{\dd}(\tau)$. Applying the weak type-B ordering of Eq.~(7) in Ref.~\cite{NavaEgger2025} to the state at release, we require
\begin{equation}
 1=D(0)>D_{\pp}(\tau)>D_{\dd}(\tau)>\epsilon,\quad S_L>1.
 \label{eq:criterionstrict}
\end{equation}
After release both copies evolve under the same target generator. The one farther from the vacuum at that instant reaches the prescribed tolerance first.

\section{Pontus--Mpemba relaxation in the thermodynamic limit}
We take even lengths along the prefixes of one infinite disorder sequence at density $N/L=1/2$. For each fixed $W>0$ the limits below hold almost surely, with fixed $0<\kappa<2$ and $R>2+W+\kappa/2$. The polarization weights and tolerance are also fixed before taking the limit. By any fixed time $t$ the mean number of particles lost is at most $2\kappa t$, so the probability of an empty chain is at most $2\kappa t/N$. Both distances thus tend to unity at fixed $t$. Their separation becomes finite on the scale $u=t/M^3$ set by the slowest mobile orbitals.

\subsection{Escape through the mobile band}
Let $G(u)$ denote the limiting probability that an initially filled far half of a clean single-spin chain has emptied at $t=M^3u$. With position measured from the right end, the projector onto the occupied half has sine-basis elements $A_{mn}=2\int_0^{1/2}\sin(m\pi x)\sin(n\pi x)\,dx$ for $m,n\ge1$. The diagonal matrix $E(u)$ has entries $E_{nn}(u)=e^{-\lambda n^2u}$, the survival probabilities of the clean band-edge modes. The two band edges make identical contributions to the vacuum probability,
\begin{equation}
 G(u)=\det\nolimits_{\ell^2}
 [I-E(u)^{1/2}A E(u)^{1/2}]^2,\quad u>0 .
 \label{eq:G}
\end{equation}
We extend $G$ by zero for $u\le0$. For $u>0$ it increases continuously from zero to one. Write $g=G(u_0)$ and $z_0=e^{-\lambda u_0}$. Keeping the lowest mode at each edge gives $1-g\ge z_0-z_0^2/4$, while the mean number remaining gives $1-g\le\sum_{n\ge1}z_0^{n^2}\le z_0/(1-z_0^3)$. These bounds determine the hold duration from the clean decay rate alone.

On the cubic time scale localization keeps particles initially in the far half of the disordered chain away from the loss. For the ensemble in Eq.~\eqref{eq:mix} and its coherent counterpart, let $\mathcal D_\alpha(u)=\lim_{L\to\infty}D_\alpha(M^3u)$, $\alpha=\dd,\pp$. For each fixed $W>0$ we find
\begin{align}
 \mathcal D_{\dd}(u)&=1-(1-p)G(u),\nonumber\\
 \mathcal D_{\pp}(u)&=1-pG(\min\{u,u_0\})\nonumber\\
 &\hspace{1.3em}-(1-p)G(u-u_0).
 \label{eq:maincurves}
\end{align}
The two contributions to the controlled vacuum probability in Eq.~\eqref{eq:maincurves} come from the two initial polarizations. The first sweep transfers the up clouds to the mobile band, where a fraction $g$ of them empty during the hold. The second sweep localizes the remaining particles, fixing this branch's contribution to the vacuum probability at $pg$ on the cubic time scale. Clouds prepared with spin down remain localized during the hold. At release their one-body covariance has the same limiting matrix elements between slow mobile modes as a freshly prepared cloud occupying the right half. This branch begins to empty at $u_0$. Appendices~\ref{app:clean} and \ref{app:scaling} derive these results for finite sweeps with loss throughout.

At release Eq.~\eqref{eq:maincurves} gives $\mathcal D_{\pp}(u_0)=1-pg$ and $\mathcal D_{\dd}(u_0)=1-(1-p)g$. For $0<p<1/2$ the controlled distance lies strictly below unity and the lag tends to $(1-2p)g>0$. Taking $L\to\infty$ at fixed $u=t/M^3$ and then $u\to\infty$ gives plateaus of height $p$ and $p(1-g)$ on the direct and controlled paths, respectively. Their difference $pg$ is the fraction of runs that started in the localized band and emptied during the hold. At fixed $L$, both distances vanish as $t\to\infty$.

\begin{figure*}[t]
\includegraphics[width=.97\textwidth]{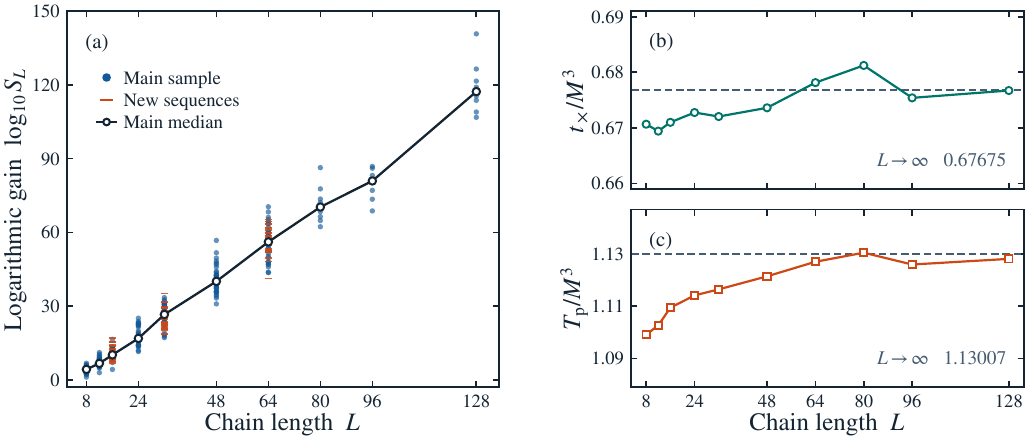}
\caption{Gain and relaxation times for the polarized ensemble at $W=4$ and $\epsilon=10^{-4}$. (a) Blue points and orange ticks show the 248 and 96 pairs of length and realization in the two samples. Open circles give the median of $\log_{10}S_L$ in the main sample. (b),(c) Medians of the first post-release crossing time and total controlled time, both in units of $M^3$ with $M=L+1$. Dashed lines show the limits in Eq.~\eqref{eq:tp}. At $L=128$ the 10th to 90th percentile ranges are $[0.6725,0.6810]$ in (b) and $[1.1232,1.1322]$ in (c).}
\label{fig:sizes}
\end{figure*}

\subsection{Crossing and completion}
On the cubic time scale the limiting curves cross once after release, with an exponential gain in total time, for
\begin{align}
 0<p&<\frac{1-z_0}{2-z_0},&
 p(1-g)&<\epsilon<\min\{p,1-g\}.
 \label{eq:range}
\end{align}
The bound $\epsilon<1-g$ ensures that the clean reference finishes after the sweeps. One can also set the hold for a prescribed tolerance. For $p=0.1$ and any fixed $0<\epsilon<0.1$, choose $u_0=\ln[1/(2\epsilon)]/\lambda$ before taking $L\to\infty$. Then $z_0=2\epsilon$ and the bounds following Eq.~\eqref{eq:G} give $2\epsilon-\epsilon^2\le 1-g\le 2\epsilon/(1-8\epsilon^3)$. These bounds and $z_0<0.2$ imply Eq.~\eqref{eq:range}. At $\epsilon=10^{-4}$ this choice recovers Eq.~\eqref{eq:clock}.

With $v=(t-\tau)/M^3$ the limiting curves meet at the unique positive solution of
\begin{equation}
 (1-p)[G(u_0+v_\times)-G(v_\times)]=pg .
 \label{eq:cross}
\end{equation}
The first crossing time $t_\times$ after release and the total controlled time obey
\begin{align}
 t_\times/M^3&\longrightarrow u_0+v_\times,\nonumber\\
 T_{\pp}/M^3&\longrightarrow u_0+
 G^{-1}\!\left(1-\frac{\epsilon-p(1-g)}{1-p}\right).
 \label{eq:tp}
\end{align}
The controlled path reaches the tolerance after the crossing, while the direct path still retains the initially localized clouds. For every fixed $\delta>0$, almost surely for all sufficiently large $L$, $D_{\pp}(t)<D_{\dd}(t)$ throughout $[\tau+M^3(v_\times+\delta),T_{\dd}]$ (Appendix~\ref{app:scaling}).

The reversal in Fig.~\ref{fig:curves}(a) occurs near $D=0.1$, three orders of magnitude above the tolerance. At release the controlled and direct distances approach $0.9000$ and $0.1002$, respectively. The residual plateau $p(1-g)\simeq2.0\times10^{-5}$ allows the controlled path to reach $\epsilon=10^{-4}$ on the cubic time scale. In the clean chain both paths follow the same curve and reach the tolerance after release for all sufficiently large $L$, giving $S_L=1$.

\subsection{Localization length and exponential gain}
Let $\gamma(E)$ be the amplitude Lyapunov exponent of the closed up-spin chain, defined by the transfer matrix in Appendix~\ref{app:endpointloss}. Write $\gamma_{\min}$ and $\gamma_{\max}$ for its minimum and maximum on $[-W-2,W+2]$. Under Eq.~\eqref{eq:range}, for each fixed $W>0$,
\begin{equation}
 \lim_{L\to\infty}\frac{\ln T_{\dd}}{L}
 =\lim_{L\to\infty}\frac{\ln S_L}{L}
 =2\gamma_{\max}>0\qquad\text{almost surely}.
 \label{eq:ratefull}
\end{equation}
Together with the positive release lag, Eqs.~\eqref{eq:tp} and \eqref{eq:ratefull} imply the strict inequalities in Eq.~\eqref{eq:criterionstrict} for all sufficiently large $L$ along almost every disorder sequence. For any fixed $K>1$ the probability of observing a reversal with $S_L>K$ tends to one. Each fixed $\kappa\in(0,2)$ gives the same exponential rate $2\gamma_{\max}$. The loss strength enters the coefficient of the cubic controlled time through $\lambda$.

The spatial structure of dissipation can itself favor extended or localized modes~\cite{Yusipov2017,Yusipov18,WYC_PRL,Jiang_3D,Xu_FlatBand}, including in the presence of disorder, interactions, and aperiodic dissipation~\cite{feng2025localization,WYC_MBL,roy2025aperiodic}. Here the coupling to the reservoir samples each orbital at just one site. The boundary weight of the longest-lived occupied orbital then determines how long the cloud takes to empty.

The filled far half selects $\gamma_{\max}$ in Eq.~\eqref{eq:ratefull}. Each up-spin orbital concentrated there has occupation close to unity in the up branch. For any fixed neighborhood of a maximizer of $\gamma$, almost surely all sufficiently long chains contain such an orbital in this energy window. Its amplitude at the lossy site is exponentially small, and the integrated boundary flux bounds its depletion even when the absorber changes the eigenmodes. One surviving orbital is enough to keep $D_{\dd}$ above $\epsilon$. The real-energy resolvent of the lossy chain bounds the survival time from above for all incident orbitals, including interference between decaying modes. Together these estimates connect the localization lengths in spectral studies~\cite{Klopp2016,Zhou2022Gap} to a many-body relaxation time at fixed trace distance (Appendix~\ref{app:exponent}). The factor of two in the exponent comes from the squared amplitude at the loss site.

\subsection{Crossing and gain in finite chains}\label{sec:samples}
With the parameters of Fig.~\ref{fig:curves}(a), the controlled ensemble lags behind at release and reaches the target first in all 344 pairs of length and disorder realization. We use two independent samples of 32 disorder sequences each. For a given sequence we retain the first $L$ sites, which correlates results at different lengths. The smallest lag at release is about $0.628$. Two later measurements establish the gain in every realization. We find $D_{\pp}(\tau+2h)<2.25\times10^{-5}$ and $D_{\dd}(Lh)>0.0133$, so monotonicity gives $S_L>Lh/(\tau+2h)>1$. The coherent preparation with $\varphi=0$ also satisfies the release ordering and $D_{\pp}(\tau+2h)<\epsilon<D_{\dd}(Lh)$ in all 344 cases. In all ten clean chains the distances agree at release to within $3\times10^{-12}$, and both paths finish after release.

At $W=4$ the gain grows rapidly with length, starting from a minimum of $S_L=12.83$ at $L=8$ [Fig.~\ref{fig:sizes}(a)]. Across the eight realizations at $L=128$, $\log_{10} S_L$ ranges from $106.81$ to $140.78$, with a median of $117.27$. We determined $T_{\pp}$ by numerical integration and enclosed each $\ln T_{\dd}$ in an interval narrower than $5\times10^{-9}$ (Appendix~\ref{app:numerics}).

The crossing and controlled completion times depend on the slow modes at the clean band edges [Figs.~\ref{fig:sizes}(b) and \ref{fig:sizes}(c)]. At $L=128$ the medians of $t_\times/M^3$ and $T_{\pp}/M^3$ are $0.67672$ and $1.12808$, already close to the predictions $0.67675$ and $1.13007$ [Eq.~\eqref{eq:tp}]. At the same size the median of $L^{-1}\ln S_L$ is $2.11$, still below the estimate $2\gamma_{\max}\simeq3.32$. The slower convergence of the growth rate reflects the scarcity of occupied orbitals that lie near the far end and have energies close to a maximum of $\gamma(E)$. For weak disorder even the onset of acceleration can require larger sizes (Appendix~\ref{app:numerics}).

\section{End spin and localization lengths}\label{sec:endspin}
The exponential rate in Eq.~\eqref{eq:ratefull} reflects the occupation of an entire interval in the localized band. We now restrict the initial localized component to a single site. Each site of $F$ still holds one particle, with all spins except the last pointing down. At site $L$ we prepare the spinor $\sqrt{q}\,|\uparrow\rangle+\sqrt{1-q}\,|\downarrow\rangle$. For $0<q<1$ and fixed $W>0$ this Slater determinant gives
\begin{align}
 \mathcal D_{\dd}(u)&=1-(1-q)G(u),\nonumber\\
 \mathcal D_{\pp}(u)&=1-G(u-u_0).
 \label{eq:curves}
\end{align}
After the first sweep the up component of the end orbital has vanishing weight in the slow clean modes and escapes during the hold with probability tending to one. The remaining cloud follows the clean escape law upon release. The release distance $D_{\pp}(\tau)$ approaches unity from below. The release lag tends to $(1-q)g$, and the limiting controlled time is $T_{\pp}/M^3\to u_{\rm tag}=u_0+G^{-1}(1-\epsilon)$. For the polarized ensemble of Eq.~\eqref{eq:mix}, the probability $pg$ of an empty chain at release keeps the limiting distance strictly below unity.

For $\epsilon<q<1$ the direct time grows exponentially with $L$. The contribution of the end spin alone keeps the direct distance above the tolerance long after the mobile particles have escaped. By Eq.~\eqref{eq:retain} this contribution is at least $q[1-o(1)]$ through $e^{bL}$ for each $0<b<2\gamma_{\min}$. Combining this estimate with the upper bound from the resolvent in Appendix~\ref{app:exponent}, we find for $g_L=L^{-1}\ln S_L$,
\begin{equation}
 0<2\gamma_{\min}\le\liminf g_L\le\limsup g_L\le2\gamma_{\max}.
 \label{eq:rates}
\end{equation}
At $q=0.1$, repeating the calculation for all 344 pairs in Fig.~\ref{fig:sizes} again gives a positive release lag and $D_{\pp}(\tau+2h)<\epsilon<D_{\dd}(Lh)$. For $q<\epsilon$ the limiting direct curve itself reaches the tolerance at $G^{-1}[(1-\epsilon)/(1-q)]$. Comparing this time with $u_{\rm tag}$ gives a positive limiting saving for $q>1-(1-\epsilon)/G(u_{\rm tag})$ within this interval. The end spin thus sets the height of the plateau that controls the direct relaxation time.

\begin{figure}[tb]
\includegraphics[width=.975\columnwidth]{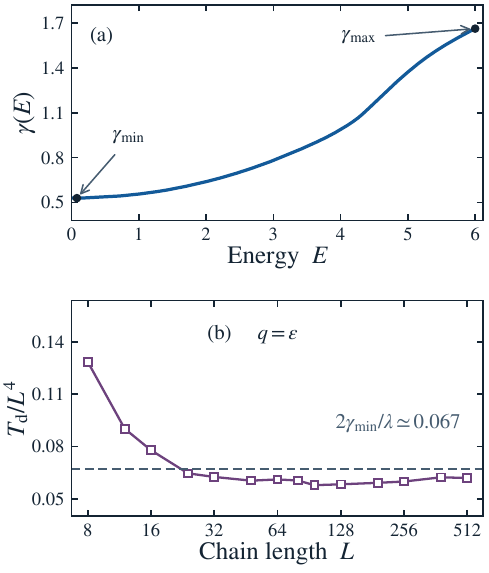}
\caption{Localization lengths and escape from the last site at $W=4$. (a) Amplitude Lyapunov exponent of the closed chain, with $\gamma(-E)=\gamma(E)$ by symmetry. Transfer-matrix estimates give $\gamma_{\min}\simeq0.530$ and $\gamma_{\max}\simeq1.661$. (b) Direct relaxation for the end-spin preparation at $q=\epsilon=10^{-4}$. Squares show the median of $T_{\dd}/L^4$ over 32 realizations at each length. The dashed line marks $2\gamma_{\min}/\lambda$ from Eq.~\eqref{eq:crit}. At $L=512$ the 10th and 90th percentiles are $0.0583$ and $0.0675$.}
\label{fig:critical}
\end{figure}

\subsection{When the localized weight equals the tolerance}
At $q=\epsilon$ even the small probability of escape from the end orbital can decide when the chain reaches the prescribed distance. For each fixed $W>0$ we obtain, almost surely,
\begin{equation}
 \frac{T_{\dd}}{L^4}\longrightarrow\frac{2\gamma_{\min}}{\lambda},
 \qquad \frac{S_L}{L}\longrightarrow\frac{2\gamma_{\min}}{\lambda u_{\rm tag}} .
 \label{eq:crit}
\end{equation}
The coefficient now measures the longest localization length. Denote the probability lost from an up particle at the last site by $\ell_L(t)$. The up contribution to the Gram matrix of the evolved orbitals is rank one with weight $w=q[1-\ell_L(t)]$. For the down contribution $B$ write $R_B=\Tr B$. The vacancy determinant implies
\begin{equation*}
 w+(1-w)(1-e^{-R_B})\le D_{\dd}(t)\le w+R_B .
\end{equation*}
Let $A_w=I_N-w|N\rangle\langle N|$ in the occupied-orbital basis, with the last column assigned to site $L$. Contractivity gives $0\le B\le A_w$. Hence $1-D_{\dd}=(1-w)\det(I_N-A_w^{-1/2}BA_w^{-1/2})$. The rescaled matrix is a positive contraction with trace at least $R_B$, giving the lower bound. The upper bound is the mean population.

At $t=cL^4$ the slowest clean probability decay rate is $(\lambda+o(1))/M^3$. A normalized left mode $l_1$ at the lower band edge has width $\Gamma_1$ and weight $1/2+o(1)$ on $F\setminus\{L\}$. Projecting the down orbitals onto this mode gives $R_B\ge(1/2+o(1))e^{-\Gamma_1t}$. Together with $R_B\le C L^2 e^{-t\min_n\Gamma_n}$ (Appendix~\ref{app:clean}), this implies $L^{-1}\ln R_B\to-\lambda c$. The end-to-end Green function gives $L^{-1}\ln\ell_L(cL^4)\to-2\gamma_{\min}$ (Appendix~\ref{app:endpointloss}). At $q=\epsilon$, the two bounds on $D_{\dd}(t)-\epsilon$ balance the residual mobile probability against the loss $q\ell_L$. Since $1-w\to1-q>0$, the lower bound is positive for $0<c<2\gamma_{\min}/\lambda$, and the upper bound is negative for $c>2\gamma_{\min}/\lambda$ at sufficiently large $L$. This proves Eq.~\eqref{eq:crit}.

At $L=512$ the median $T_{\dd}/L^4$ is $0.0619$, close to the prediction $2\gamma_{\min}/\lambda\simeq0.0671$ from the independent transfer-matrix calculation [Fig.~\ref{fig:critical}]. For the smallest end-to-end loss, an interval calculation agrees with the numerical flux integral to within $3.1\times10^{-13}$ in relative terms (Appendix~\ref{app:numerics}).

\section{Experimental implementation}\label{sec:exp}
Two internal states of a fermionic atom in an optical lattice can realize the two spin channels. Experiments on matter waves and lattice gases have resolved localization and relaxation as a function of disorder~\cite{Billy2008,Roati2008,Schreiber2015,Luschen2017,Morong2021}. A bichromatic speckle field permits separate control of the potentials experienced by two internal states~\cite{Lecoutre2022}. Tuning the light shift close to zero for one state provides the mobile channel in Eq.~\eqref{eq:disorder}. The two sweeps can be implemented by a spatially uniform radio-frequency field with a smooth envelope and a time-dependent phase, as detailed in Appendix~\ref{app:exchange}. Spin rotations also permit a comparison with coherent transfer in spin-dependent quasiperiodic potentials~\cite{Sarkar2025}. Single-site addressing~\cite{Weitenberg2011} would allow the end spin to be rotated separately for the preparation in Sec.~\ref{sec:endspin}.

Experiments with optical lattices have achieved local removal and measurement of atoms~\cite{Barontini2013,Exp3}, spin-selective loss~\cite{Huang2023Loss}, and controlled dissipation in interacting gases~\cite{Exp7,Exp8,Exp_new1}. Measurements of particle flow, coherence, and correlations resolve the effects of the drive and loss on transport~\cite{Exp4,Exp5,Exp_new2,Exp_new3}. For the reversal in Fig.~\ref{fig:curves}, each run need only distinguish an empty chain from an occupied one. The two polarizations can be prepared separately and their nonempty fractions combined with the weights in Eq.~\eqref{eq:mix}. The comparison uses the same disorder realization on both paths and equal loss rates for the two spins.

The reversal can be detected by sampling at two times. As an example, take $J/(2\pi\hbar)=500$~Hz and the dimensionless parameters of Fig.~\ref{fig:curves}(a). The peak off-diagonal matrix element of the drive is then $2\pi\hbar\times4.5$~kHz, and the loss rate at site 1 is $2\pi\times500$~s$^{-1}$. For $L=8$, Eq.~\eqref{eq:clock} gives $1.80$~ms per sweep and a $125$~ms hold. In all 32 realizations at this size, $D_{\pp}-D_{\dd}$ exceeds $0.627$ at release ($\tau\simeq129$~ms) and falls below $-0.079$ at $3\tau/2\simeq193$~ms. The computed crossing times range from $141$ to $163$~ms after preparation. These readouts resolve the reversal at probabilities well above the tolerance $10^{-4}$. At the same hopping strength the hold alone lasts $6.17$~s for $L=32$. To bound the gain, a separate pair of measurements can establish $D_{\pp}(\tau+2h)<\epsilon<D_{\dd}(Lh)$ as in Sec.~\ref{sec:samples}. The number of repetitions and the efficiency of detecting a single remaining atom set the precision of this test.

\section{Conclusions and outlook}
Anderson localization gives a particle far from the lossy end of a chain an exponentially long lifetime. When disorder acts on one spin component, a global field can release the longest-lived particles first. The first sweep transfers the initially localized clouds into the mobile band while trapping the initially mobile majority. By the end of the hold, more chains have emptied on the direct path. The second sweep releases the trapped majority, and the driven ensemble overtakes the directly relaxing one. In a clean chain or a chain with identical disorder for both spins, spin-rotation symmetry keeps the two distances equal at all times. A spatially varying spin splitting makes the transport sensitive to the drive, and Anderson localization sets the scale of the gain.

The crossing time and the gain probe different parts of the spectrum. At fixed density, extended orbitals near the clean band edges set the $L^3$ scale of both the crossing and the total controlled time. On the direct path, a single occupied orbital with exponentially small boundary weight can keep the entire cloud above the prescribed distance. Filling a macroscopic interval in the disordered band selects the shortest localization length and gives the almost-sure growth rate $2\gamma_{\max}$ for the gain. Confining the initial localized weight to the last site changes which orbitals matter. When that weight equals the tolerance, the first leakage across the disordered chain competes with the last mobile particles to leave. The direct time then grows as $L^4$ with coefficient $2\gamma_{\min}/\lambda$, which measures the longest localization length.

An optical lattice with independently tunable light shifts for two internal states offers a direct test of this mechanism. The fraction of empty chains measures the reversal, and the contrast between common and spin-selective disorder isolates the role of the spatially varying splitting. Introducing weak disorder into the mobile channel would allow one to follow the crossing as the chain length approaches the localization length of that channel. Interactions can also change the order of relaxation in quantum dots, bosonic lattices, and systems with long-range couplings~\cite{QME_dot1,QME_dot2,OpenQME11,QME31,QME15}. In our setup an on-site Hubbard interaction preserves the uniform-splitting symmetry and vanishes on both fully polarized branches of the direct path. During a sweep, neighboring spins in a random potential can rotate through different angles, allowing hopping to create double occupancy. Measuring the lag and crossing time as a function of interaction strength would reveal how collisions modify the transfer between the two bands. Whether the exponential gain survives at fixed nonzero interaction strength in the thermodynamic limit remains open.

\begin{acknowledgments}
This work is supported by the National Natural Science Foundation of China (Grant Nos. 12304290, 12505017, and 12674355) and Beijing National Laboratory for Condensed Matter Physics (2025BNLCMPKF017). L.P. also acknowledges support from the Fundamental Research Funds for the Central Universities (010-63263115).
\end{acknowledgments}

\section*{Data availability}
The data and computer code supporting this study are available from the corresponding authors upon reasonable request.

\section*{AI Use Disclosure}
The authors specified the physical comparisons and requested checks of the limiting arguments and finite-size results. OpenAI ChatGPT and Codex assisted with code development, numerical analysis and figure preparation. Appendix~\ref{app:numerics} describes the computational checks.

\appendix

\section{Loss and exchange in the presence of disorder}
\label{app:exchange}

\subsection{One-body representation}
Write $T$ for the hopping matrix, $P_1=|1\rangle\langle1|$, $H_A=T+W\operatorname{diag}\eta$, $H_c=T$, and $U_\sigma(t)=\exp[(-iH_\sigma-aP_1)t]$ for $\sigma=A,c$. During a sweep the full one-particle propagator includes Eq.~\eqref{eq:drive}. These propagators are contractions. For a Slater input, if $X$ contains the evolved occupied orbitals, the one-body covariance under linear losses is $XX^\dagger$~\cite{Prosen2008,Bravyi2005}. Diagonalizing it gives independent fermion occupations. Equivalently the Gram matrix of the parts emitted into initially empty bath modes is $I_N-X^\dagger X$. The probability that all particles have left is its determinant. Thus
\begin{align}
 D&=1-\det(I_N-X^\dagger X),\nonumber\\
 1-e^{-\|X\|_{\rm F}^2}&\le D\le \|X\|_{\rm F}^2=\langle\hat N\rangle .
 \label{eq:gram}
\end{align}
For a state supported on the number sectors $0,\ldots,N$, comparison of the nonempty-sector projector with $\hat N$ and $\hat N/N$ bounds the nonempty probability between $\langle\hat N\rangle/N$ and $\langle\hat N\rangle$.
Here $\|\cdot\|_{\rm F}$ denotes the Frobenius norm and $\|\cdot\|$ the operator norm. The distance is nonincreasing, since only loss changes the vacuum probability. A free hold of positive duration is strictly contractive at finite $L$. Indeed a zero integrated boundary flux would require vanishing amplitude at the first site for the entire hold, and successive time derivatives then force every site amplitude to vanish.

The coherent preparation requires a matrix element of the vacuum probability between different Slater states. Let $U(t,0)$ act on the full one-particle space and let $Q_\sigma$ embed the occupied sites with spin $\sigma$. The emission map records the jump time $0\le r\le t$ and spin label $\sigma$ through $(B_t f)(r,\sigma)=\sqrt\kappa\,\langle1,\sigma|U(r,0)f\rangle$. Integrating the norm loss gives $B_t^\dagger B_t=I-U(t,0)^\dagger U(t,0)\equiv K_t$. Between jump times the Slater orbitals evolve by the one-body propagator. Applying a jump contracts one orbital with $\sqrt\kappa\langle1,\sigma|$ and sums over the removed columns with alternating signs. Iterating gives the determinant of the $N$ emitted amplitudes at the ordered jump times. In the product of two such amplitudes the signs from a common permutation cancel. Integrating over the ordered simplex and summing spin labels therefore gives the Gram determinant
\begin{equation*}
 \langle F_\uparrow|\mathcal E_t^\dagger(P_{\vac})|F_\downarrow\rangle
   =\det(Q_\uparrow^\dagger K_t Q_\downarrow),
\end{equation*}
where $\mathcal E_t$ is the many-body channel and $P_{\vac}$ the vacuum projector. Since $Q_\uparrow^\dagger Q_\downarrow=0$, one can replace $K_t$ by $K_t-I/2$ on the right. Its norm is at most $1/2$, giving the uniform interference bound for $|\Phi_p\rangle$ in Sec.~\ref{sec:protocol}. The direct propagator is spin diagonal, so the matrix element vanishes. For a hold of positive length $K_t$ is positive definite, and so is its $N$th exterior power on the input sector. Every such preparation then has positive vacuum probability.

\subsection{Localization with a lossy end}
For fixed $W>0$, the finite-volume dynamical localization estimate for the closed one-dimensional Anderson model [Eq.~(4.3) of Ref.~\cite{HSS2012}] reads
\begin{equation}
 \mathbb E\sup_{t\in\mathbb R}
 |\langle i|e^{-iH_A t}|j\rangle|\le C e^{-\mu|i-j|},
 \label{eq:local}
\end{equation}
with $C,\mu>0$ independent of $L$. Let $Q$ embed the $N$ far-half site orbitals and $P_F=QQ^\dagger$. Markov's inequality, a union bound and Borel--Cantelli imply that almost surely, for every sufficiently large $L$, the supremum for $i=1$ and all $j\in F$ is at most $e^{-\mu L/4}$. Duhamel's formula bounds the norm of $(U_A(t)-e^{-iH_A t})|j\rangle$ by $at\sup_u|\langle1|e^{-iH_A u}|j\rangle|$. Summing the squared column errors proves that $U_A(t)Q$ preserves norms up to an exponentially small error for $0\le t\le e^{bL}$, for example with $b=\mu/8$. For an arbitrary initial cloud, put $K=I-U_A(h)^\dagger U_A(h)$. Averaging the Duhamel bound gives $\mathbb E\sum_{j>m}K_{jj}\le C'h e^{-\mu m}$. Taking $m=\lceil7\ln L/\mu\rceil$ makes the right-hand side summable for the cubic hold. Since $0\le K\le I$, $\Tr K=O(\ln L)$ almost surely. Thus the expected loss for any up-spin covariance $0\le C_\uparrow\le I$ is bounded by $\Tr K$.

\subsection{Uniform error of a finite sweep}
In scaled time write the generator as $\mathcal A(u)=-i H_{\rm s}(u)+\mathcal A_0$, where $\|\mathcal A_0\|\le 2+W+a$. A purely transverse drive of amplitude $R\sin\theta$ and azimuth satisfying $\dot\phi=-2R\cos\theta(t/s)$, $\phi(0)=0$, gives the same equation in a rotating frame. Since $\theta(1-u)=\pi-\theta(u)$, the frame returns to the identity at $t=s$. Both the amplitude and the physical angular speed are bounded independently of $L$.

The circle $\Gamma$ centered at $-iR$ with radius $R$ separates the two spectral clusters. The Neumann series about the normal spin term gives $\|\mathcal R_z\|\le(R-2-W-a)^{-1}$ for $\mathcal R_z=(z-\mathcal A)^{-1}$ on $\Gamma$, uniformly in $L$ and the realization. The Riesz projection $P=\oint_\Gamma\mathcal R_z\,dz/(2\pi i)$ and its first three derivatives are uniformly bounded. The endpoint generators are block diagonal, so $P(0)$ projects onto spin up and $P(1)$ onto spin down. Define
\begin{align*}
 \mathcal J(Y)&=\oint_\Gamma \mathcal R_z[P,Y]\mathcal R_z\frac{dz}{2\pi i},\\
 F_1&=\mathcal J(P'),\qquad
 F_2=(I-2P)F_1^2+\mathcal J(F_1').
\end{align*}
The contour gives $[\mathcal A,\mathcal J(Y)]=[P,[P,Y]]$. Since $P'$ is off diagonal relative to $P$, $[\mathcal A,F_1]=P'$. Differentiating $PF_1+F_1P=F_1$ gives $[\mathcal A,F_1^2]=F_1'-PF_1'-F_1'P$, hence $[\mathcal A,F_2]=F_1'$. For the forward propagator $\partial_u V(u,0)=s\mathcal A(u)V(u,0)$ put $\Pi=P+F_1/s+F_2/s^2$. Then
\[
 \frac{d}{du}\{V(1,u)\Pi(u)V(u,0)\}
 =s^{-2} V(1,u)F_2'(u)V(u,0).
\]
The contour bounds give $\sup_u(\|F_2\|+\|F_2^\prime\|)\le C$, uniformly in $L$ and in the sample. Both propagators contract. The sweep has $\theta'(0)=\theta'(1)=0$, so $F_1$ vanishes at both endpoints. Integration gives $\|P(1)V(1,0)-V(1,0)P(0)\|\le C/s^2$. The two endpoint projections select opposite spins, so both same-spin blocks obey this operator-norm bound. The total Frobenius error on $N$ incident orbitals is $O(\sqrt N/s^2)=o(1)$ for Eq.~\eqref{eq:clock}.

\section{The clean band edges}
\label{app:clean}
For $T-iaP_1$, the wave $\psi_j=\sin[(M-j)k]$ has energy $\mathcal E=-2\cos k$. The boundary condition reads $\sin(Mk)=ia\sin[(M-1)k]$. On a fixed narrow strip with $a e^{|\operatorname{Im}k|}<1$ define
\[
 f(k)=\frac{\log(1-ia e^{ik})-\log(1-ia e^{-ik})}{2i}.
\]
Both logarithms are analytic there. The boundary equation away from $k=0,\pi$ gives $e^{2iMk}=e^{2if(k)}$. Write $\vartheta_n=n\pi/M$ for $1\le n\le L$. Since $f(0)=f(\pi)=0$ and $f'$ is bounded on a smaller strip, $|f(\vartheta)|\le C\sin\vartheta$ on $[0,\pi]$. For all large $M$ the map $k\mapsto\vartheta_n+f(k)/M$ preserves the disk of radius $2C\sin\vartheta_n/M$ about $\vartheta_n$ and has Lipschitz constant at most $1/2$ there. Its fixed point $k_n$ has real part in $(0,\pi)$. Distinct $n$ give distinct $Mk_n-f(k_n)$ and hence distinct energies, accounting for all $L$ modes. Uniformly in $n$,
\begin{align*}
 k_n&=\vartheta_n+f(\vartheta_n)/M+O(\sin\vartheta_n/M^2),\\
 \operatorname{Im}f(\vartheta)
 &=-\tfrac14\ln\frac{1+a^2+2a\sin\vartheta}{1+a^2-2a\sin\vartheta}.
\end{align*}
The imaginary part in the second line is negative and its magnitude is comparable to $\sin\vartheta$ for fixed $0<a<1$. Thus
\[
 \Gamma_n=-2\operatorname{Im}\mathcal E_n
 =-4\sin(\operatorname{Re} k_n)\sinh(\operatorname{Im} k_n)
 \asymp \sin^2\vartheta_n/M .
\] At either edge $M^3\Gamma_n\to\lambda n^2$ for fixed index $n$ counted from that edge. Since $M^3\Gamma_n\ge c\min(n,M-n)^2$, the minimum lies among finitely many edge indices for large $M$, and $M^3\min_n\Gamma_n\to\lambda$.

The projectors are $\psi_n\psi_n^{\mathsf T}/(\psi_n^{\mathsf T}\psi_n)$ by complex symmetry. Their Frobenius norms remain bounded because $\|\psi_n\|^2=O(L)$ and
\[
 \psi_n^{\mathsf T}\psi_n
 =\frac L2-\frac{\sin(Lk_n)\cos(Mk_n)}{2\sin k_n}
 =\frac L2+O(1).
\]
The root formula gives $\sin(Lk_n)=O(\sin\vartheta_n)$. At fixed edge index, $|k_n-\vartheta_n|=O_n(M^{-2})$, so each unnormalized entry differs from the real sine wave by $O_n(M^{-1})$. After normalization the vector error in Euclidean norm and projector error in Frobenius norm are $O_n(M^{-1})$. Left and right vectors are conjugate up to phase. Thus at $t/M^3\to u>0$ the omitted propagator after keeping $K$ modes per edge has Frobenius norm at most $C\sum_{n>K} e^{-c u n^2}$. At fixed $K$ replace the retained projectors by the orthogonal ones of the closed chain. Keeping the exact time factors, of modulus at most one, gives Frobenius error $O_K(M^{-1})$. Summing the squared moduli and taking $L\to\infty$ before $K\to\infty$ yields
\begin{equation}
\|U_c(t)\|_{\rm F}^2\longrightarrow 2\sum_{n\ge1}e^{-\lambda n^2u}.\label{eq:cleanlimit}
\end{equation}
Each closed-chain sine mode has exactly half its weight in $F$ for even $L$ by reflection. Applying the same approximation before restricting the input to $F$ gives $\|U_c(t)Q\|_{\rm F}^2\to\sum_{n\ge1}e^{-\lambda n^2u}$. At $t=cL^4$, summing all $L$ projectors gives $\|U_c(t)\|_{\rm F}^2\le C L^2 e^{-t\min_n\Gamma_n}$, sufficient for Eq.~\eqref{eq:crit}.

\subsection{A sufficient bound using only particle numbers}
For the parameters of Fig.~\ref{fig:curves}(a), particle-number bounds alone establish the PME of Eq.~\eqref{eq:mix}. Put $B_j=2\sum_{n\ge1}z_0^{jn^2}$, the limit in Eq.~\eqref{eq:cleanlimit} for a clean evolution of duration $jh$. At release the direct distance is at most $p+(1-p)B_1/2+o(1)$. In the initially down branch of the controlled path the first sweep puts $N-o(N)$ particles into the up channel. The two sweeps remove at most $4\kappa s$ particles in expectation, and the hold removes at most $O(\ln L)$ from the up channel by Appendix~\ref{app:exchange}. Hence $D_{\pp}(\tau)\ge1-p-o(1)$. The direct up branch also gives $D_{\dd}(\tau)\ge p-o(1)$. Strict contraction during the hold gives $D_{\pp}(\tau)<1$ at finite $L$ by Appendix~\ref{app:exchange}.

After an additional $2h$ every down block contributes at most $B_2+o(1)$ particles. The final up block comes from the down component during the hold, up to an $o(1)$ Frobenius error from incomplete exchange. This component has squared norm at most $B_1+o(1)$ for an initially up cloud and $o(1)$ for an initially down cloud. Consequently $D_{\pp}(\tau+2h)\le pB_1+B_2+o(1)$. For the parameters of Fig.~\ref{fig:curves}, $pB_1+B_2<4.01\times10^{-5}$. By the Duhamel estimate following Eq.~\eqref{eq:local}, the direct up branch survives through $e^{\mu L/8}$. The gain is therefore at least exponential. The determinant calculation in Appendix~\ref{app:scaling} determines the limiting distances and the crossing time.

\section{Limiting survival curves and the crossing time}
\label{app:scaling}

We use $s=2\sqrt L$ and $h=u_0M^3$ for any fixed $u_0>0$. For a Slater input including the single end spin as a special case, write the spin blocks as $QD_\uparrow$ and $QD_\downarrow$ with $Q$ from Appendix~\ref{app:exchange}. The diagonal matrices $D_\sigma$ satisfy $|D_{\uparrow,jj}|^2=p_j$ and $|D_{\downarrow,jj}|^2=1-p_j$. The phases can vary across the occupied sites. Assume $\sum_j p_j=O(1)$ and $r_L=\prod_j(1-p_j)\to r$. The two sweeps and the localized hold preserve the projection of the filled interval onto the slow clean modes in the limit.

\subsection{A determinant for the clean chain}

With the origin at the right boundary, the closed chain has normalized modes $\phi_n(j)=(2/M)^{1/2}\sin[\pi n(M-j)/M]$. In Eq.~\eqref{eq:G}, $A$ is an orthogonal projection (multiplication by the indicator of the half interval in position space), and $E$ is diagonal. Each band edge contributes one determinant. If $0\le C_L\le I$ agrees with $P_F$ in all matrix elements between fixed band-edge modes $\phi_n,\phi_{M-n}$ up to $o(1)$, then for $t/M^3\to u>0$,
\begin{equation}
 \det[I-U_c(t)C_L U_c(t)^\dagger]\longrightarrow G(u).
 \label{eq:generalclean}
\end{equation}

Truncate the clean band-edge expansion to $K$ modes at each edge. The Frobenius norm of the omitted propagator is bounded by $C\sum_{n>K}\exp(-c u n^2)$, and the retained projectors approach the closed-chain projectors in Frobenius norm. For fixed $K$, the retained propagator is thus approximated by an orthogonal spectral sum whose coefficients have squared moduli tending to $E_{nn}(u)$. The covariance error obeys the trace-norm bound
\begin{align*}
 &\|BC_L B^\dagger-DC_LD^\dagger\|_1\\
 &\hspace{1.5em}\le(\|B\|_{\rm F}+\|D\|_{\rm F})\|B-D\|_{\rm F}.
\end{align*}
Here $B$ is the full propagator and $D$ is the truncated sum of orthogonal projectors carrying the exact complex time factors. Both are contractions with Frobenius norms bounded uniformly in $K$ and large $L$ at fixed $u>0$, by the summable band-edge bound. For positive contractions the determinant of the vacancy matrix changes by at most the trace norm of the covariance change. This follows by differentiating along the line segment, as the adjugate has operator norm at most one. In the retained mode basis the phases cancel by diagonal unitary conjugation. The matrix elements of $P_F$ within either band edge converge to $A_{mn}$ by Riemann summation. Matrix elements across the two edges vanish by the alternating sign in $\phi_{M-n}(j)=(-1)^{M-j+1}\phi_n(j)$. Sending $K$ to infinity gives Eq.~\eqref{eq:generalclean}, since the limiting kernel is positive and trace class. Its trace is $\tfrac12\sum_{n\ge1}e^{-\lambda n^2u}$.
For a quantitative check put $z=e^{-\lambda u}$ and truncate $E$ to the first $K$ entries, giving $G_K$. In the equivalent kernel $A^{1/2}EA^{1/2}$ the discarded part is positive with trace $\tfrac12\sum_{n>K}z^{n^2}$. The determinant estimate and the square in Eq.~\eqref{eq:G} give $0\le G_K-G\le z^{(K+1)^2}/(1-z^{2K+3})$. The reported switch-off and crossing constants can thus be enclosed using $K=5$ and rational interval arithmetic.

\subsection{Direct evolution}

At any time bounded by a polynomial in $L$, localization in the far half implies $Q^\dagger U_A^\dagger U_A Q=I_N+O(e^{-cL})$ in operator norm almost surely. Put $B_L(t)=Q^\dagger U_c(t)^\dagger U_c(t)Q$. Orthogonality of the spin channels gives
\begin{align*}
 I_N-X_{\rm d}^\dagger X_{\rm d}
 &=D_\downarrow^\dagger(I_N-B_L)D_\downarrow
     +\mathcal E_L,\\
 \mathcal E_L&=D_\uparrow^\dagger Q^\dagger(I-U_A^\dagger U_A)QD_\uparrow .
\end{align*}
The trace norm of $\mathcal E_L$ is exponentially small. By the vacancy formula in Eq.~\eqref{eq:gram}, $D_{\rm d}(t)=1-r_L\det(I_N-B_L(t))+o(1)$. Sylvester's identity and Eq.~\eqref{eq:generalclean} now give $D_{\rm d}(t)\to1-rG(u)$ for $t/M^3\to u>0$. In a clean chain with the marked input, the extra spin-up column has squared norm $q\|U_c(t)|L\rangle\|^2=o(1)$ by the same edge expansion. The missing down weight at $L$ has vanishing edge matrix elements. Hence both clean trajectories have limit $1-G(u)$. For $W>0$ the direct determinant factorization also holds for arbitrary textures, because $\|\mathcal E_L\|_1\le N\|Q^\dagger(I-U_A^\dagger U_A)Q\|$. For the disordered channel the localization estimate remains valid through $t=e^{bL}$ with a sufficiently small $b>0$. At this time the clean contribution has vanished by the clean width estimates and $D_{\rm d}(e^{bL})\to 1-r$.

\subsection{Locality of the exchange sequence}

Let $B_1$ be the block of the first sweep taking down to up and $B_2$ the block of the second taking up to down. Their complementary same-spin blocks have operator norm $O(1/s^2)$. Define the contraction $V=B_2 U_A(h) B_1$ and put $\ell=\lceil L^{7/8}\rceil$. Each factor and its adjoint admit an approximation of bandwidth $\ell$ with operator-norm error smaller than any inverse power of $L$. They also preserve norms up to $o(1)$ uniformly on unit vectors initially supported farther than $2\ell$ from the loss.

For a sweep, expand the time-ordered propagator in hopping, keeping the full on-site evolution between hops. The on-site factors are contractions. Matrix elements at separation larger than $\ell$ are bounded by $\sum_{m\ge\ell}(2s)^m/m!$, which remains smaller than any inverse power even after multiplication by $L$. This estimate holds for every partial sweep and for the reversed adjoint evolution. The integrated boundary flux from a unit vector farther than $2\ell$ is then negligible. Removing the same-spin output changes the squared norm by at most $O(s^{-4})$.

For the disordered hold, the closed-chain localization bound, a union bound and Borel--Cantelli give exponentially small matrix elements in $\ell$ uniformly in time at all separations at least $\ell$. Duhamel's estimate gives exponentially small errors in $\ell$ for columns of $U_A(h)$ at distance at least $\ell$ from the boundary, since $h=O(L^3)$. At separation larger than $\ell$ at least one index is this far away. Complex symmetry $U_A(h)^{\mathsf T}=U_A(h)$ permits using that index as the column. Complex conjugation gives the adjoint estimates. For example, the probability of a closed-chain amplitude exceeding $e^{-\mu\ell/2}$ at any separation at least $\ell$ is at most $C L^2 e^{-\mu\ell/2}$ by Eq.~\eqref{eq:local}. The bound is summable in $L$. The factor $h$ in Duhamel's bound and the factor $L$ converting entrywise to operator-norm bounds preserve faster-than-polynomial decay.

For every fixed lower or upper edge index $n$, these properties imply
\begin{equation}
 \|(V P_F V^\dagger-P_F)\phi_n\|=o(1).
 \label{eq:keepedge}
\end{equation}
Indeed, split $\phi_n$ into the parts inside and outside $F$, omitting a strip of width $8\ell$ on either side of the central cut. The omitted norm is $O(\sqrt{\ell/L})$. For the outer part, $V^\dagger$ has negligible amplitude in $F$. For the inner part $x$, $V^\dagger x$ stays inside $F$ up to $o(1)$ and preserves its norm up to $o(1)$, by applying the two properties successively. Positivity of $I-VV^\dagger$ gives $\|(I-VV^\dagger)x\|^2\le\|x\|^2-\|V^\dagger x\|^2=o(1)$. This proves Eq.~\eqref{eq:keepedge}.

Locality also bounds the overlap of a single evolved site with a slow clean mode. For $Y=V$ or any single sweep block,
\begin{equation}
 \max_j|\langle\phi_n|Y|j\rangle|=O(\sqrt{\ell/L})+o(1).
 \label{eq:columnedge}
\end{equation}
Each column has norm at most one and is concentrated within $3\ell$ sites of its center, whereas $\|\phi_n\|_\infty\le\sqrt{2/M}$. The estimate therefore holds uniformly in the column index.

\subsection{Survival after the second sweep}

Let $B_0$ denote the first sweep block taking up to down. Since $\sum_j p_j=O(1)$, the initial up component enters the mobile channel with bounded Frobenius norm. The hold reduces this norm to $\|U_c(h)B_0 QD_\uparrow\|_{\rm F}=o(1)$. For each retained clean edge mode the squared norm of its incident row is bounded by $\sum_j p_j$ times the squared maximum in Eq.~\eqref{eq:columnedge}. It tends to zero. The discarded modes are controlled by the same Frobenius tail as in Eq.~\eqref{eq:generalclean}. All terms containing a same-spin sweep block have Frobenius norm $O(\sqrt N/s^2)=o(1)$. Hence
\begin{align*}
 \|X_{{\rm p},\uparrow}(\tau)\|_{\rm F}&=o(1),\\
 X_{{\rm p},\downarrow}(\tau)&=VQD_\downarrow+o_{\rm F}(1).
\end{align*}
Here $o_{\rm F}(1)$ denotes an error vanishing in Frobenius norm. For the down covariance the leading term is $VP_FV^\dagger-VQ\,{\rm diag}(p_j)Q^\dagger V^\dagger$. The subtracted term has vanishing band-edge matrix elements by Eq.~\eqref{eq:columnedge} and $\sum_j p_j=O(1)$. The errors in the covariance vanish in operator norm by contraction. Equations~\eqref{eq:keepedge} and \eqref{eq:generalclean} therefore apply to the actual down covariance. The vanishing Frobenius norm of the up block at release makes its contribution to the subsequent Gram matrix vanish in trace norm. Thus $D_{\pp}(\tau+M^3 v)\to1-G(v)$ for $v>0$. Sending $v\downarrow0$ and using monotonicity proves $D_{\pp}(\tau)\to1$. Monotonicity extends the limit to all earlier times and to $t/M^3\to u_0$, giving $\Delta_\tau\to rG(u_0)$. The divergent trace of the positive kernel at the origin implies $G(0^+)=0$, and its vanishing trace at large $u$ gives $G(+\infty)=1$.

\subsection{The polarized ensemble}
Setting every $p_j=0$ above gives the down branch. For the initially up branch the direct distance tends to one at any polynomial time. The first sweep transfers the cloud to the clean channel with an error $O(\sqrt N/s^2)$ in Frobenius norm. The block $B_0$ satisfies Eq.~\eqref{eq:keepedge} in place of $V$ by the same locality argument. Equation~\eqref{eq:generalclean} now gives a vacancy probability $G(u)$ for $0<u<u_0$ and $g$ immediately before the second sweep. The second sweep transfers the survivors to the localized band. Their contribution to the nonempty probability stays at $1-g+o(1)$ for a further time of order $M^3$, as follows from the loss estimate below.

Put $Y=U_c(h)B_0Q$ and let $B$ be the down-to-up block of the second sweep. For post-release times $0\le x\le C M^3$ define the positive contraction $J_x=I-B^\dagger U_A(x)^\dagger U_A(x)B$. Let $\Pi_K$ project onto the first $K$ closed-chain sine modes at each band edge. Removing the first $4\ell$ sites of any retained $\phi_n$ costs $O(\sqrt{\ell/L})$ in norm. The rest stays more than $2\ell$ from the loss up to a vanishing error after applying $B$. The norm estimates for the disordered hold apply uniformly up to $CM^3$. Thus at fixed $K$, summing over the retained modes gives
\[
 \sup_x\|J_x^{1/2}\Pi_K\|_{\rm F}^2
 \le\sum_{n}\sup_x(1-\|U_A(x)B\phi_n\|^2)=o(1).
\] By Appendix~\ref{app:clean},
\[
 \lim_{K\to\infty}\limsup_{L\to\infty}
 \|(I-\Pi_K)Y\|_{\rm F}=0 .
\]
Using $\|Y\|\le1$ and splitting at $\Pi_K$ now gives
$\sup_x\|Y^\dagger J_xY\|_1=\sup_x\|J_x^{1/2}Y\|_{\rm F}^2=o(1)$.
The neglected same-spin outputs have $o(1)$ Frobenius norm and $\|Y\|_{\rm F}=O(1)$, so their contribution to the Gram matrix also vanishes in trace norm. The vacuum probability of the up branch remains $g+o(1)$ throughout the interval. Combining the branches proves Eq.~\eqref{eq:maincurves}. Monotonicity and the matching one-sided limits include the switching instant itself. For either polarized input the clean reference follows directly from Eq.~\eqref{eq:generalclean} and spin symmetry.

\subsection{Uniqueness on the scaled time axis}

The function $\log G(u)$ is strictly increasing and strictly concave for $u>0$. To prove this, replace the kernel by $K(u)=A^{1/2}E(u)A^{1/2}$ using Sylvester's identity. It has norm strictly below one. The derivatives $-K'$ and $K''$ are positive, nonzero and trace class. With $R_c=(I-K)^{-1}$ the derivatives are
\begin{align*}
 \tfrac12(\log G)' &=-{\rm Tr}(R_c K')>0,\\
 \tfrac12(\log G)''&=-{\rm Tr}(R_c K'')
   -{\rm Tr}\big[(R_c^{1/2}K'R_c^{1/2})^2\big]<0.
\end{align*}
For Eq.~\eqref{eq:curves}, the strict concavity makes $G(v)/G(v+u_0)$ strictly increasing from zero to one. For the polarized ensemble the crossing equation involves a difference of two values of $G$. The diagonal exponentials give $R_c(v+u_0)\le R_c(v)$ and $-K'(v+u_0)\le z_0[-K'(v)]$.
The trace of a product of two positive operators is monotone in either argument with the other fixed. Thus $(\log G)'(v+u_0)\le z_0(\log G)'(v)$. At any solution of Eq.~\eqref{eq:cross},
\[
 \frac{G(v)}{G(v+u_0)}
 =1-\frac{pg}{(1-p)G(v+u_0)}
 \ge\frac{1-2p}{1-p}>z_0 .
\]
It follows that $G'(v+u_0)<G'(v)$ at every root. The difference $\mathcal D_{\pp}-\mathcal D_{\dd}$ starts positive at release and tends to $-pg$. Every zero is a strictly downward crossing, hence there is exactly one.

For each path, monotonicity and continuity of the limit give uniform convergence on compact intervals by bracketing on a fine mesh. This also holds in $v=(t-\tau)/M^3$ since $\tau/M^3\to u_0$. For each $0<\delta<v_\times$ and all sufficiently large $L$, the gap $D_{\pp}-D_{\dd}$ stays positive on $[0,v_\times-\delta]$ and is negative at $v_\times+\delta$. This brackets the first post-release crossing. Strict decrease of the limiting controlled curve at the threshold gives the second limit in Eq.~\eqref{eq:tp}. For any $\delta>0$ choose $K>v_\times+\delta$ with $\mathcal D_{\pp}(u_0+K)<\epsilon$. On $[v_\times+\delta,K]$ the limiting gap has a fixed sign and a strictly positive minimum magnitude. Beyond $K$ the controlled copy stays below $\epsilon$ while the direct distance remains at least $\epsilon$ until $T_{\dd}$.

\section{Endpoint loss and the Lyapunov exponent}
\label{app:endpointloss}

Set $J=1$ and $0<a=\kappa/2<1$. In this appendix write $\omega_j$ for the full on-site energies of $H_A$, independent and uniform on $[-W,W]$, $W>0$, and set $H_*=H_A-iaP_1$. For a particle prepared on the last site the total loss is
\begin{align*}
 \ell_L(t)&=1-\|e^{-iH_*t}|L\rangle\|^2 \\
 &=\kappa\int_0^t|\langle1|e^{-iH_*u}|L\rangle|^2du .
\end{align*}
For each fixed $c>0$ the end-to-end loss obeys the almost-sure limit
\begin{equation}
 \lim_{L\to\infty}\frac{\ln\ell_L(cL^4)}{L}
 =-2\gamma_{\min},\qquad \gamma_{\min}=\min_{E\in\mathbb R}\gamma(E)>0 ,
 \label{eq:endpointloss}
\end{equation}
where $\gamma(E)$ is the Lyapunov exponent for amplitudes of the closed chain. The factor of two comes from the squared amplitude in the boundary flux.

\subsection{Logarithmic potential of the closed spectrum}

Let $\nu_L$ be the expectation of the empirical eigenvalue measure normalized to mass one. Its support lies in $[-B,B]$ with $B=W+2$. Its moments converge to those of the infinite-chain density of states measure $\nu$, since each diagonal entry of a fixed power of the Hamiltonian depends on a finite neighborhood and the fraction of sites affected by the ends vanishes. Compact support gives weak convergence. Both $\nu_L$ and $\nu$ have density bounded by $1/(2W)$. For $z=E+iy$ with $y>0$, the diagonal resolvent is $[(z-H_A)^{-1}]_{jj}=(z-\omega_j-\Sigma_j(z))^{-1}$, where the self-energy is independent of $\omega_j$ and has nonpositive imaginary part. Averaging the negative imaginary part of this expression over $\omega_j$ gives at most $\pi/(2W)$. Summing, normalizing and taking $y\downarrow0$ proves the bound.

Writing $d_L(z)=\det(z-H_A)$, we obtain, for any $y_L\ge0$ tending to zero,
\begin{align}
 \frac{1}{L}\mathbb E\ln|d_L(E+iy_L)|
 &=\int\ln|E+iy_L-x|\,d\nu_L(x) \nonumber\\
 &\longrightarrow \int\ln|E-x|\,d\nu(x)
 \equiv \mathfrak g(E).
 \label{eq:logpotential}
\end{align}
Convergence is uniform on compact energy intervals. Replacing $\ln|z-x|$ by $\ln\max\{|z-x|,r\}$ costs at most $r/W$ in the integral. For fixed $r>0$ the truncated functions are uniformly Lipschitz in $z$, so weak convergence suffices before taking $r\downarrow0$. The uniform approximation gives continuity of $\mathfrak g$.

To identify $\mathfrak g$ through the Thouless relation~\cite{Thouless1972}, take the transfer matrices in a gauge with positive unit hopping,
\[
 M_j(E)=\begin{pmatrix} E-\omega_j & -1\\ 1 & 0\end{pmatrix},
 \qquad \mathcal M_L=M_L\cdots M_1 .
\]
Denote the determinant on $[j,k]$ by $d_{j:k}$. The four entries of $\mathcal M_L$ are $d_L,-d_{2:L},d_{1:L-1},-d_{2:L-1}$ in row order. Upon division by $d_L$, the last three are, up to signs, two endpoint diagonal entries of the resolvent and its principal minor on the two endpoints. Thus with $\rho=\operatorname{dist}(E,\sigma(H_A))$,
\[
 1\le \frac{\|\mathcal M_L(E)\|}{|d_L(E)|}
 \le (1+\rho^{-1})^2
\]
almost surely at each fixed real $E$. The density bound gives $\Pr(\rho<r)\le Lr/W$, so the expected logarithm of the upper bound is $O(\ln L)$. Taking $y_L=0$ in Eq.~\eqref{eq:logpotential} proves
$\gamma(E)=\lim_{L\to\infty}L^{-1}\mathbb E\ln\|\mathcal M_L(E)\|=\mathfrak g(E)$.
The subadditive ergodic theorem identifies this deterministic limit with the almost-sure growth rate of the transfer norm at each fixed energy. Since $\mathfrak g(E)$ increases outward on each component of $|E|>B$, its global minimum occurs on $[-B,B]$.

\subsection{Uniform control at polynomial energy resolution}

Take $y=L^{-r}$, $r>0$, and let $I$ be a contiguous subchain of length $m\le L$. Changing one potential in $I$ changes $L^{-1}\ln|d_I(E+iy)|$ by at most $L^{-1}\ln(1+2W/y)$, by the rank-one determinant identity in both directions and the bound $1/y$ on the resolvent. The bounded-differences inequality bounds the probability of a deviation $b>0$ from the mean by $2\exp[-2Lb^2/\ln^2(1+2W/y)]$, since at most $L$ variables enter. The normalized logarithm is $1/y$-Lipschitz in $E$. A mesh of spacing $y/L$ in a fixed compact interval $\mathcal K$ has $O(L^{r+1})$ points. Summing over this mesh, all $O(L^2)$ subchains and all $L$ gives a finite bound for each $b>0$.

For $m\le\sqrt L$ the density bound gives $\mathbb E|\ln|d_I(E+iy)||=O(m)$ uniformly on $\mathcal K$, by summing the absolute logarithms over the eigenvalues. For $m>\sqrt L$ the mean per site converges uniformly to $\gamma(E)$ by Eq.~\eqref{eq:logpotential}, since $m\to\infty$ and $y\to0$ along every such subsequence. Borel--Cantelli at countably many $b\downarrow0$ now gives, almost surely,
\[
 \sup_{I,\,E\in\mathcal K}
 \frac{\big|\ln |d_I(E+iL^{-r})|-|I|\gamma(E)\big|}{L}
 \longrightarrow0 .
\]
This holds on one event for $r=2,4,7$ and all compact intervals (by integer exhaustion), even at sample-dependent energies. For $z=E+iy$ the full dissipative determinant $d_*(z)=\det(z-H_*)$ has the same limiting logarithm per site as $d_L(z)$ since
\[
 1\le \left|\frac{d_*(z)}{d_L(z)}\right|
 =\left|1+ia[(z-H_A)^{-1}]_{11}\right|\le 1+a/y .
\]

\subsection{From frequency to time}

The end-to-end cofactor has modulus one. Plancherel's identity therefore gives
\begin{align}
 I_L(y)&=\int_0^\infty e^{-2yu}\,d\ell_L(u)\nonumber\\
 &=\frac{\kappa}{2\pi}\int_{\mathbb R}
     \frac{dE}{|d_*(E+iy)|^2}.
 \label{eq:laplaceflux}
\end{align}
Choose $R_*>B+1$ with $\ln(R_*-B)>\gamma_{\min}$. On $[-R_*,R_*]$ uniform convergence bounds the integral by $C e^{-2L(\gamma_{\min}-b)}$ for each fixed $b>0$ at large $L$. A fixed neighborhood of a minimizer with $\gamma(E)<\gamma_{\min}+b$ gives the matching lower bound as $b\downarrow0$. For $|E|>R_*$, $|d_*|\ge|d_L|\ge(|E|-B)^L$, so the integral of $|d_*|^{-2}$ over both tails is at most $2(R_*-B)^{1-2L}/(2L-1)$. Consequently $L^{-1}\ln I_L(L^{-r})\to-2\gamma_{\min}$ almost surely for the chosen $r$.

Since the total lost weight is at most one, at $t=cL^4$ we have
\[
 I_L(L^{-2})-e^{-2cL^2}\le\ell_L(t)
 \le e^{2c}I_L(L^{-4}).
\]
The two bounds prove Eq.~\eqref{eq:endpointloss} on a common probability-one event for all $c>0$. Finally the finite-volume dynamical localization estimate used above bounds the closed end-to-end amplitude uniformly in time by $e^{-\mu L/4}$ almost surely for all large $L$, with some $\mu>0$. Duhamel's formula and contractivity give
\[
 \ell_L(t)\le 2a \int_0^t
 |\langle1|e^{-iH_Au}|L\rangle|\,du .
\]
At $t=cL^4$ this upper bound is $O(L^4 e^{-\mu L/4})$, proving strict positivity of $\gamma_{\min}$. The two Laplace weights control the time integral including all interference terms.

\subsection{Survival on exponential time scales}
The minimum Lyapunov exponent gives a quantitative lower bound on the time needed to empty a macroscopic part of the far end. For fixed $0<c<1$, let $F_c$ project onto $j>cL$ and put $K(t)=I-U_A(t)^\dagger U_A(t)$. The integrated loss obeys, almost surely,
\begin{equation}
 \Tr[F_c K(e^{bL})]\longrightarrow0
 \quad\text{for}\quad 0<b<2c\gamma_{\min} .
 \label{eq:retain}
\end{equation}
At exponential energy resolution, a two-level estimate separates the nearest eigenvalue of the closed chain from the others~\cite{Minami1996,CGK2009}. If $N_I$ counts eigenvalues in $I$ and $N_I^{(j)}$ is the count after deleting site $j$, interlacing gives $N_I-1\le N_I^{(j)}$. The single-site spectral average above then implies
\begin{align*}
 \mathbb E[N_I(N_I-1)]
 &\le\sum_j\mathbb E\big[\langle j|\mathbf1_I(H_A)|j\rangle N_I^{(j)}\big]\\
 &\le L(L-1)(|I|/2W)^2 .
\end{align*}
In the last step we first average over $\omega_j$, then apply the density bound to the deleted matrix. Cover $[-B,B]$ by intervals of length $2L^{-5}$ with step $L^{-5}$. The probability of any gap smaller than $L^{-5}$ is $O(L^{-3})$. Thus almost surely the minimum spacing is at least $L^{-5}$ for all sufficiently large $L$.

Take $y_0=L^{-7}$, $y=e^{-bL}$, and let $E_k$ be the closed eigenvalue nearest to $E$. The other factors in $d_L$ have $|E-E_m|\ge L^{-5}/2$. For large $L$ we have $0<y<y_0$, and
\begin{align*}
 \prod_{m\ne k}\frac{(E-E_m)^2+y_0^2}{(E-E_m)^2+y^2}
 \le(1+4L^{-4})^{L-1}\le e^{4L^{-3}} .
\end{align*}
Only the nearest root needs its full Lorentzian denominator. For the numerator in the cofactor formula
\[
 |[(E+iy-H_*)^{-1}]_{1j}|=
 \frac{|d_{j+1:L}(E+iy)|}{|d_*(E+iy)|},
\]
use the larger value at $y_0$, with the empty determinant equal to one. Uniformly over the $L$ right subchains and on each compact energy interval,
\[
 \ln |d_{j+1:L}(E+iy_0)|=(L-j)\gamma(E)+o(L).
\]
This is the subchain estimate above at $r=7$. In the denominator, $|d_*(E+iy)|\ge|d_L(E+iy)|$ for every $y>0$. Combining the full-chain estimate at $y_0$ with the comparison of the other $L-1$ factors gives, for $j>cL$ and $z=E+iy$,
\begin{align*}
 |[(z-H_*)^{-1}]_{1j}|^2
 \le e^{-2c\gamma_{\min}L+o(L)}
 \left(1+\frac{y_0^2}{(E-E_k)^2+y^2}\right).
\end{align*}
The integral of the parenthesis over the compact interval is $O(1+L y_0^2/y)$ by partition into nearest-eigenvalue intervals. For $|E|>2(B+a)$ the Neumann expansion starts at hopping distance $j-1$, so the resolvent entry is bounded by $2|E|^{-1}[(B+a)/|E|]^{j-1}$. The integrated squared tail is exponentially small for $j>cL$. Applying Eq.~\eqref{eq:laplaceflux} to the column of site $j$ with $y=1/t$ bounds $K_{jj}(t)$ by $e^2$ times its weighted loss. Consequently for some $d>0$,
\begin{align*}
 \Tr[F_cK(e^{bL})]
 &\le C L e^{-2c\gamma_{\min}L+o(L)}
       (1+\pi L y_0^2 e^{bL})\\
 &\quad +O(L e^{-dL}).
\end{align*}
This tends to zero for $b<2c\gamma_{\min}$. Take the intersection of the probability-one events for rational admissible $b,c$. Monotonicity in time and inclusion of the terminal intervals extend the conclusion to all strict choices by increasing $b$ and decreasing $c$ slightly. Site $L$ belongs to every such interval. Taking $c\uparrow1$ proves the stated lower bound for the end spin.

For a box distribution the density constraint also gives an explicit bound. Among probability densities bounded by $1/(2W)$ the integral of $\ln|E-x|$ is smallest when the closest interval $[E-W,E+W]$ is filled at maximal density. Thus $\gamma_{\min}\ge\ln W-1$, which is useful at $W>e$.

\section{Exponential time for a filled interval}
\label{app:exponent}
For Eq.~\eqref{eq:mix} and $|\Phi_p\rangle$ the up branch contributes weight $p>\epsilon$ on the direct path. We keep $H_*=H_A-iaP_1$. We intersect the probability-one event in Appendix~\ref{app:endpointloss} with the far-end block events proved below for a countable sequence $\delta\downarrow0$.

\subsection{Uniform upper bound}
Consider the real-energy resolvent with $y=(E-H_*)x$. For $|E|\le W+2$ the homogeneous solution from the left end and the response to each source $y_k$ have coefficients given by subinterval determinants. In the negative hopping convention the spatial recurrence gives
\begin{align*}
 x_j={}&(-1)^{j-1}d_{1:j-1}(E)x_1\\
 &+\sum_{k<j}(-1)^{j-1-k}d_{k+1:j-1}(E)
 (y_k-ia\delta_{k1}x_1).
\end{align*} For every subinterval $I$, $|d_I(E)|\le|d_I(E+iL^{-7})|\le e^{|I|\gamma(E)+o(L)}$ uniformly by the subchain argument in Appendix~\ref{app:endpointloss}. Hence
\[
 \|x\|\le e^{\gamma_{\max}L+o(L)}(|x_1|+\|y\|),
 \qquad a|x_1|^2\le\|x\|\|y\|.
\]
For $|E|>W+2$ the real part of $\langle x,y\rangle$ and $\|T\|=2\cos(\pi/M)$ give $\|x\|\le C L^2\|y\|$. Combining both regions and absorbing the square root of $\|x\|/\|y\|$ gives
\[
 \mathcal B_L=\sup_{E\in\mathbb R}\|(E-H_*)^{-1}\|
 \le e^{2\gamma_{\max}L+o(L)} .
\]
Every eigenvalue has negative imaginary part, so the causal propagator is integrable at finite $L$ with Fourier multiplier $i(E-H_*)^{-1}$. Convolution with $\mathbf 1_{[0,t_0]}(t)U_A(t)x$ gives $\min(t,t_0)U_A(t)x$ for $t\ge0$. Plancherel and contraction imply
\[
 t_0^3\|U_A(t_0)x\|^2/3\le\mathcal B_L^2 t_0\|x\|^2 .
\]
Set $t_0=4\mathcal B_L$. The operator norm at $t_0$ is at most $\sqrt3/4$. For $n=\lceil C\ln L\rceil$ with $C>1/[2\ln(4/\sqrt3)]$, the semigroup law gives $\|U_A(nt_0)\|_{\rm F}\le\sqrt L(\sqrt3/4)^n=o(1)$. By Appendix~\ref{app:clean} the clean contribution is also $o(1)$ after a further $M^3\ln L$. The mean number remaining bounds the distance, proving the upper bounds in Eqs.~\eqref{eq:ratefull} and \eqref{eq:rates}.

\subsection{A highly localized occupied orbital}
Fix $0<\delta<\min(1/2,\gamma_{\max})$. By continuity, even for a band-edge maximum we can choose $I=(E_0-r,E_0+r)$ strictly inside the band with $\gamma>\gamma_{\max}-\delta$ on $I$. Write $E_0=v-2\cos\theta$ with $|v|<W$ and $0<\theta<\pi$. The last $\lfloor\delta L\rfloor$ sites carry spectral weight in $I$ almost surely for all sufficiently large $L$.

On a block of $m$ consecutive sites take a normalized Dirichlet sine wave $\psi$ at the allowed wave number $k_m$ closest to $\theta$ and extend it by zero. Its residual obeys
\begin{align*}
 \|(H_A-E_0)\psi\|
 &\le 2|\cos\theta-\cos k_m|\\
 &\quad+\max_{\rm block}|\omega_j-v|+2/\sqrt{m+1}.
\end{align*}
Choose $m$ large and fixed, then require every potential on the block to be close enough to $v$ to make the residual less than $r/2$. The probability $P$ of this event is positive. The probability of finding no such block in disjoint trials at the far end is at most $(1-P)^{\lfloor\delta L/m\rfloor}$, summable over $L$. By Borel--Cantelli a suitable block exists eventually almost surely. The spectral theorem gives $\langle\psi|\mathbf1_I(H_A)|\psi\rangle\ge3/4$. Among the normalized closed eigenvectors $u_k$ there is one with $E_k\in I$ and $|\langle u_k|\psi\rangle|^2\ge3/(4L)$. At some site $j>(1-\delta)L$ in the block it obeys $|u_k(j)|\ge\sqrt{3/(4mL)}$.

To estimate the other end of this eigenvector, take $y_0=L^{-7}$. Uniformly in $k$,
\begin{align*}
 |d_L(E_k+iy_0)|&=y_0|d'_L(E_k)|
 \prod_{n\ne k}\left(1+\frac{y_0^2}{(E_k-E_n)^2}\right)^{1/2}.
\end{align*}
By the spacing estimate of Appendix~\ref{app:endpointloss} the product lies between one and $\exp[O(L^{-3})]$. The uniform logarithmic estimate thus implies
$\ln|d'_L(E_k)|=L\gamma(E_k)+o(L)$, including for the sample-dependent choice of $k$. Taking the residue of the closed-chain resolvent yields
\begin{align}
 |u_k(1)u_k(j)|
 &=\frac{|d_{j+1:L}(E_k)|}{|d'_L(E_k)|}
\le e^{-j\gamma(E_k)+o(L)} .\label{eq:residue}
\end{align}
Here the numerator is bounded by its modulus at $E_k+iy_0$. Dividing Eq.~\eqref{eq:residue} by the polynomial lower bound at $j$ gives $|u_k(1)|\le e^{-j\gamma(E_k)+o(L)}$. For $i\le\max\{L/2,(1-2\delta)L\}$ the left recurrence gives
\[
 |u_k(i)|=|d_{1:i-1}(E_k)u_k(1)|
 \le e^{-(j-i+1)\gamma(E_k)+o(L)} .
\]
The mass is therefore concentrated within the last $2\delta L$ sites, and $\|P_Fu_k\|\to1$. The filled interval occupies this orbital with probability tending to one in the up branch.

\subsection{Survival in the presence of loss}
For any unit input $f$, Duhamel's formula gives
\begin{align*}
 &|\langle u_k|(U_A(t)-e^{-iE_kt}I)f\rangle|\\
 &\quad\le a|u_k(1)|\int_0^t|\langle1|U_A(r)f\rangle|\,dr\\
 &\quad\le a|u_k(1)|\sqrt{t/\kappa}.
\end{align*}
The last bound follows from the integrated loss identity and Cauchy--Schwarz. Taking $f=Qz$ and maximizing over unit $z$ gives
\[
 \|\langle u_k|U_A(t)Q\|\ge\|P_Fu_k\|-a|u_k(1)|\sqrt{t/\kappa}.
\]
At $t=e^{bL}$ with $0<b<2(1-\delta)(\gamma_{\max}-\delta)$ the error tends to zero. The square of the left side is the occupation of $u_k$ in the up branch and tends to one. The fermionic occupation operator satisfies $n_{u_k}\le I-P_{\vac}$. Consequently $D_{\dd}(e^{bL})\ge p-o(1)>\epsilon$. Taking a countable sequence $\delta\downarrow0$ proves the lower bound in Eq.~\eqref{eq:ratefull}. Equation~\eqref{eq:tp} gives $\ln T_{\pp}=o(L)$ and completes the proof.

\section{Numerical methods and reproducibility}
\label{app:numerics}

\subsection{Disorder samples and limiting curves}

We generated the $\eta_j$ in Eq.~\eqref{eq:disorder} in site order with NumPy's PCG64 generator, drawing uniformly from $[-1,1]$. Both paths use the same realization. Each length takes the first $L$ entries of a sequence. Figure~\ref{fig:curves}(a) uses seed 20000. For Fig.~\ref{fig:sizes} the main sample uses seeds 20000--20031 at $L=8,12,16,24,32,48,64$ and 20000--20007 at $L=80,96,128$. The second sample uses seeds 31000--31031 at $L=16,32,64$. For a separate test at $L=8$ we reduced $W$ to $0.1$ (seed 0), keeping the control parameters of Fig.~\ref{fig:curves}(a). The controlled path lagged at release by $\Delta_\tau\simeq1.19\times10^{-3}$. Here the direct path finished first, with $S_L\simeq0.893$.

We retained 64 modes per edge in Eq.~\eqref{eq:G} for the limiting curves in Fig.~\ref{fig:curves}. The tail bound in Appendix~\ref{app:scaling} permits a separate interval calculation of the crossing and completion times using five modes per edge. For the parameters of Fig.~\ref{fig:curves}, $g\simeq0.99980001$. The scaled completion time of the clean reference tends to $0.58325$, above the limiting release time $u_0\simeq0.53936$.

\subsection{Relaxation times and the first crossing}

For each direct time in Fig.~\ref{fig:sizes}(a), we isolated the roots of the lossy tridiagonal characteristic polynomial using complex interval arithmetic. We constructed the spectral projectors and evaluated the Slater determinant in Eq.~\eqref{eq:gram} for each polarization. A normalized right mode $\psi$ has width $\Gamma=\kappa|\psi(1)|^2$. We kept the oscillatory cross terms between retained modes and bounded the omitted propagator for $\Gamma t>128$ by summing the corresponding projector norms times $e^{-64}$. Opposite signs of $D_{\dd}-\epsilon$ at the endpoints enclosed each $\ln T_{\dd}$ in an interval narrower than $5\times10^{-9}$. Full matrix exponentials reproduced both signs for seed 20000 at the six lengths up to $L=48$ and for seeds 20006 and 20027 at $L=8$.

OpenAI ChatGPT and Codex assisted with the implementation of the interval checks and the propagation algorithms. We propagated the occupied orbitals through each sweep using an adaptive eighth-order Runge--Kutta method (DOP853) with relative and absolute tolerances $10^{-10}$ and $3\times10^{-13}$. The hold and the evolution after release use static propagators. For seed 20000 at $L=8$ and 16, Richardson extrapolation of midpoint products with 2048 and 4096 steps per sweep reproduced both scaled times in Fig.~\ref{fig:sizes} to within $4\times10^{-10}$. We computed $\ln S_L$ by subtracting the numerical $\ln T_{\pp}$ from the midpoint of the interval for $\ln T_{\dd}$.

To locate the first post-release crossing we bracketed a sign change of $D_{\pp}-D_{\dd}$ and subdivided the earlier interval back to release. Since each distance decreases monotonically, $D_{\pp}(t_2)>D_{\dd}(t_1)$ excludes a crossing anywhere in $[t_1,t_2]$. Repeating the propagation at a relative tolerance of $6\times10^{-11}$ confirmed the signs on either side of the reported crossing and completion times at offsets of $10^{-7}$ in $t/M^3$ for all 344 cases.

\subsection{Lyapunov exponents and end-to-end loss}

For Fig.~\ref{fig:critical}(a) we averaged the logarithmic growth per site over 32 products of $65\,536$ transfer matrices from Appendix~\ref{app:endpointloss}. Starting from $(1,0)^{\mathsf T}$, we normalized the vector every 32 steps. We initialized PCG64 once with seed 313337 and drew 32 potentials per site, one for each product. We used the same sequences across the energy grid $0\le E\le6$ with spacing $0.02$.

For Fig.~\ref{fig:critical}(b) we used seeds 20000--20031 at all 14 lengths, adding $L=192,256,384,512$ to the ten main-sample lengths. Writing $z_n$ for the poles of the end-to-end resolvent, we computed their residues from $1/d_*^\prime(z_n)$ up to a common sign. We integrated the flux by summing all pairs of residues, including the terms with distinct poles. A common logarithmic scale kept the products within floating-point range. At $q=\epsilon$ the determinant factorization in Sec.~\ref{sec:endspin} gives
\begin{align*}
 D_{\dd}-\epsilon&=(1-w)D_c-q\ell_L,\\
 D_c&=1-\det(I_N-A_w^{-1/2}BA_w^{-1/2}).
\end{align*}
We located the threshold by equating the logarithms of the positive terms $(1-w)D_c$ and $q\ell_L$. This avoids rounding $D_{\dd}$ to $\epsilon$ before the sign of the difference can be resolved. For a rescaled Gram matrix of trace $m<e^{-42}$ we used $m$ for $D_c$, since $m-m^2/2\le D_c\le m$. The smallest loss was $\ell_L(T_{\dd})\simeq9.78\times10^{-243}$ at $L=512$ (seed 20013). An interval evaluation of the residue sum gave a relative discrepancy below $3.1\times10^{-13}$.

\bibliography{references}
\end{document}